\documentclass[a4paper,11pt]{article}
\usepackage{pos}
\title{Probing Hadronic Interaction Models with Hybrid Muon Observables in Air Showers}
\ShortTitle{Hybrid Muon Observables in Air Showers}

\author*[a]{Lilly Pyras}
\author[a]{Dennis Soldin}
\author[b]{Felix Riehn}

\affiliation[a]{Department of Physics and Astronomy, University of Utah,\\
  Salt Lake City, UT 84112, USA}

\affiliation[b]{Department of Physics, TU Dortmund University,\\
  44221 Dortmund, Germany}

\emailAdd{lilly.pyras@utah.edu}

\abstract{Simulations of air showers predict fewer muons than observed, a deficit known as the Muon Puzzle that points to shortcomings of the hadronic interaction models. At the IceCube Neutrino Observatory, the surface array IceTop detects muons above about 1\,GeV, while the in-ice detector detects muons above about 500\,GeV from the same shower. Since the high-energy muons originate mainly from the first interactions and the low-energy muons from the whole cascade, such hybrid measurements can help to identify where in the shower development the deviations arise. Using CORSIKA simulations with seven hadronic interaction models, including the most recent ones, we study the numbers of GeV and TeV muons, their ratio, the apparent maximum muon production depth $X_\mu^\mathrm{max}$ and the lateral slope. The models differ by up to about 50\% in the number of GeV muons, 22\% in the number of TeV muons and 150\,g/cm$^2$ in $X_\mu^\mathrm{max}$, but only by a few percent in the lateral slope. Since each observable reflects a different aspect of the cascade, no single one discriminates all models. Combined, they also allow the largest model differences to be distinguished from a change in the primary composition.}

\FullConference{International Symposium on Very High Energy Cosmic Ray Interactions (ISVHECRI2026)\\
5-10 July, 2026\\
Lecce, Italy\\}

\begin{document}
\maketitle

%=====================================================================
\section{Introduction}
\label{sec:intro}
%=====================================================================
High-energy cosmic rays can only be studied through the extensive air showers they produce in the atmosphere. Their energy and mass are reconstructed based on detailed Monte Carlo simulations. Crucial ingredients are the hadronic interaction models, which rely on extrapolations beyond the energies and phase space covered by accelerators and on phenomenological descriptions of soft quantum chromodynamics~\cite{Albrecht:2025kbb,Albrecht:2021cxw}. Since muons are mostly decay products of charged pions and kaons, which are in turn produced in hadronic interactions, they carry direct information on the hadronic part of the shower. Air-shower experiments, most prominently the Pierre Auger Observatory~\cite{PierreAuger:2014ucz,PierreAuger:2016nfk}, observe more muons than the simulations predict at the highest energies. A combined analysis of nine experiments found that this \emph{Muon Puzzle} becomes more pronounced at higher energies~\cite{Dembinski:2019uta,Soldin:2021wyv,Cazon:2020zhx}, which is generally attributed to an incomplete description of hadronic interactions~\cite{Albrecht:2021cxw}. The shower-to-shower fluctuations of the muon number are dominated by the first interaction~\cite{Cazon:2018gww}. Since the fluctuations measured at the Pierre Auger Observatory are compatible with the simulations~\cite{PierreAuger:2021qsd}, the muon deficit is thought to accumulate gradually over many generations of the cascade rather than to arise from a large deviation in the first interaction. This argument is based on low-energy muons, which are produced late in the shower, so the stage of the shower development at which the discrepancy emerges is still unknown.

The IceCube Neutrino Observatory (IceCube)~\cite{Aartsen:2016nxy} is equipped with both a surface array, IceTop~\cite{IceCube:2012nn}, and an in-ice detector at a depth of more than 1.4\,km. The GeV muon density measured with IceTop between 2.5 and 120\,PeV agrees with Sibyll~2.1~\cite{Ahn:2009wx}, while EPOS-LHC~\cite{Pierog:2013ria} and QGSJet-II-04~\cite{Ostapchenko:2013pia} overestimate it~\cite{IceCubeCollaboration:2022tla}. The mean number of muons with $E_\mu > 500$\,GeV, here called TeV muons, is reproduced by the models~\cite{IceCube:2025baz}. EPOS-LHC, however, cannot describe the GeV and the TeV measurement at the same time. More sophisticated reconstructions that determine both muon numbers for every single shower are currently being developed~\cite{IceCube:2023suf,Lincoln:ICRC2025, Draper_2026}. TeV muons are mostly produced in the first few interactions, GeV muons predominantly in the later part of the cascade. Comparing the two in the same shower thus tests how the energy is distributed between early and late stages.

This contribution presents a simulation study of such hybrid observables, extended by the apparent maximum muon production depth and the slope of the lateral muon distribution. We discuss for each observable which differences between current hadronic interaction models it is sensitive to. How well the models could be separated with realistic experimental uncertainties is addressed in a forthcoming paper~\cite{Pyras:paper}.

%=====================================================================
\section{Simulations and Hadronic Interaction Models}
\label{sec:sim}
%=====================================================================
The simulations were produced with CORSIKA~7~\cite{Heck:1998vt} using FLUKA~\cite{Ferrari:2005zk, Ballarini:2024fluka} for hadronic interactions at low energies. The simulation set contains 100 showers each for proton, helium, oxygen and iron primaries with energies $E_0 = 10^6$, $10^7$, $10^8$ and $10^9$\,GeV, at zenith angles with $\cos\theta = 1.00$, 0.85 and 0.70. To match IceCube conditions, we use a South Pole atmosphere for April and an observation level of 2840\,m above sea level, which corresponds to a vertical depth of 698\,g/cm$^2$.

Seven high-energy hadronic interaction models are compared. Sibyll~2.1~\cite{Ahn:2009wx} predates the LHC; Sibyll~2.3d \cite{Riehn:2019jet}, EPOS-LHC~\cite{Pierog:2013ria} and QGSJet-II-04~\cite{Ostapchenko:2013pia} include LHC data. The most recent models are EPOS-LHC-R~\cite{Pierog:2025ixr}, whose tuning also used air-shower measurements, QGSJet-III~\cite{Ostapchenko:2024jsg} and Sibyll$^\bigstar$~\cite{Riehn:2024prp}. Sibyll$^\bigstar$ modifies Sibyll~2.3d by increasing the production of $\rho^0$ mesons and baryon--antibaryon pairs, such that it approaches the muon number observed by the Pierre Auger Observatory at $E_0 \approx 10^{10}$\,GeV without contradicting accelerator measurements.

As the primary mass of an individual shower is not known, all predictions are averaged over the four primaries using the elemental fractions of the Global Spline Fit 2026 (GSF)~\cite{fedynitch2026globalsplinefitunified}, including their uncertainties. We checked that the results also hold for other composition models, in particular H3a~\cite{Gaisser:2011klf} and GST~\cite{Gaisser:2013bla}. Using them instead of GSF changes the differences between the models by no more than about 2 percentage points in the muon numbers below $E_0 = 10^9$\,GeV (6 percentage points at $E_0 = 10^9$\,GeV) and by no more than 5\,g/cm$^2$ in $X_\mu^\mathrm{max}$ (14\,g/cm$^2$ at $E_0 = 10^9$\,GeV).

%=====================================================================
\section{GeV and TeV Muons}
\label{sec:Nmu}
%=====================================================================
\begin{figure}[t]
\centering
\includegraphics[width=0.49\textwidth]{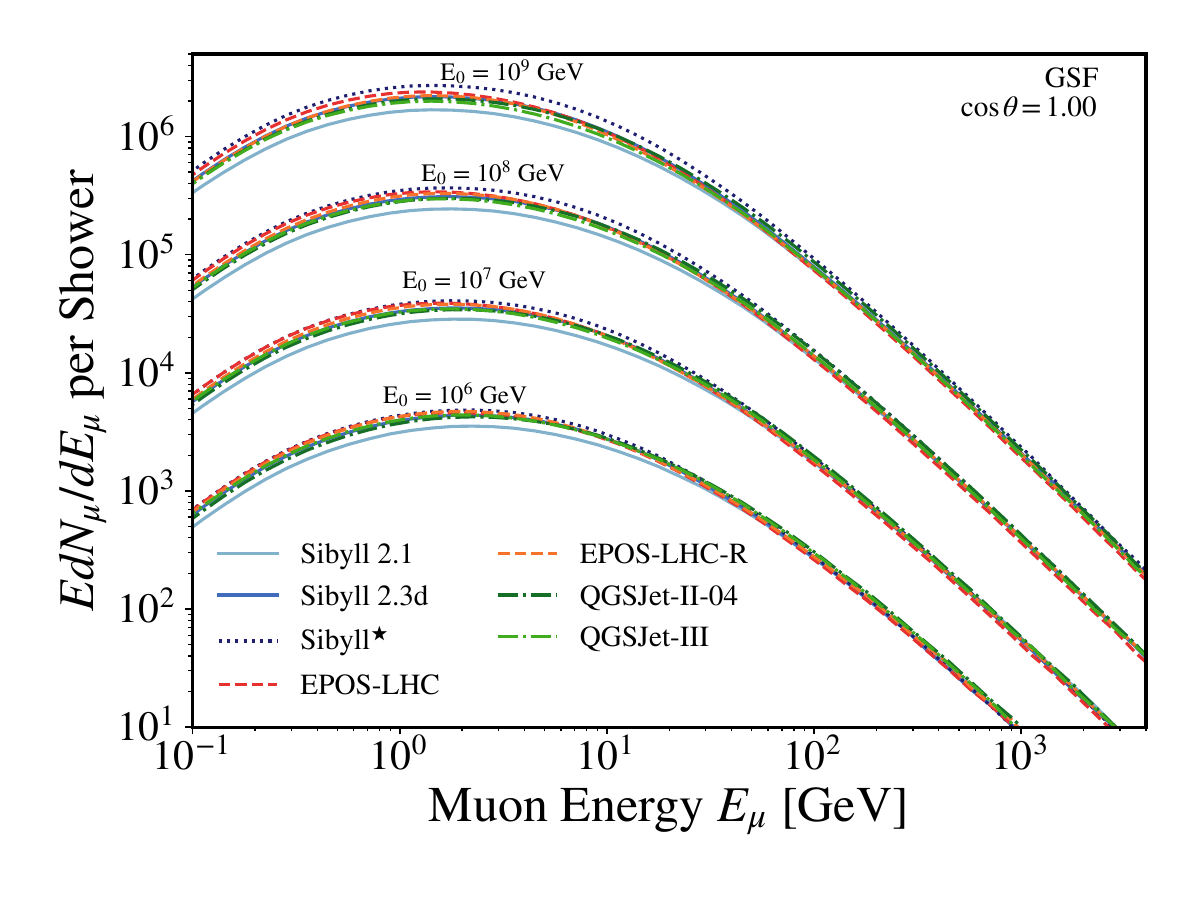}\hfill
\includegraphics[width=0.49\textwidth]{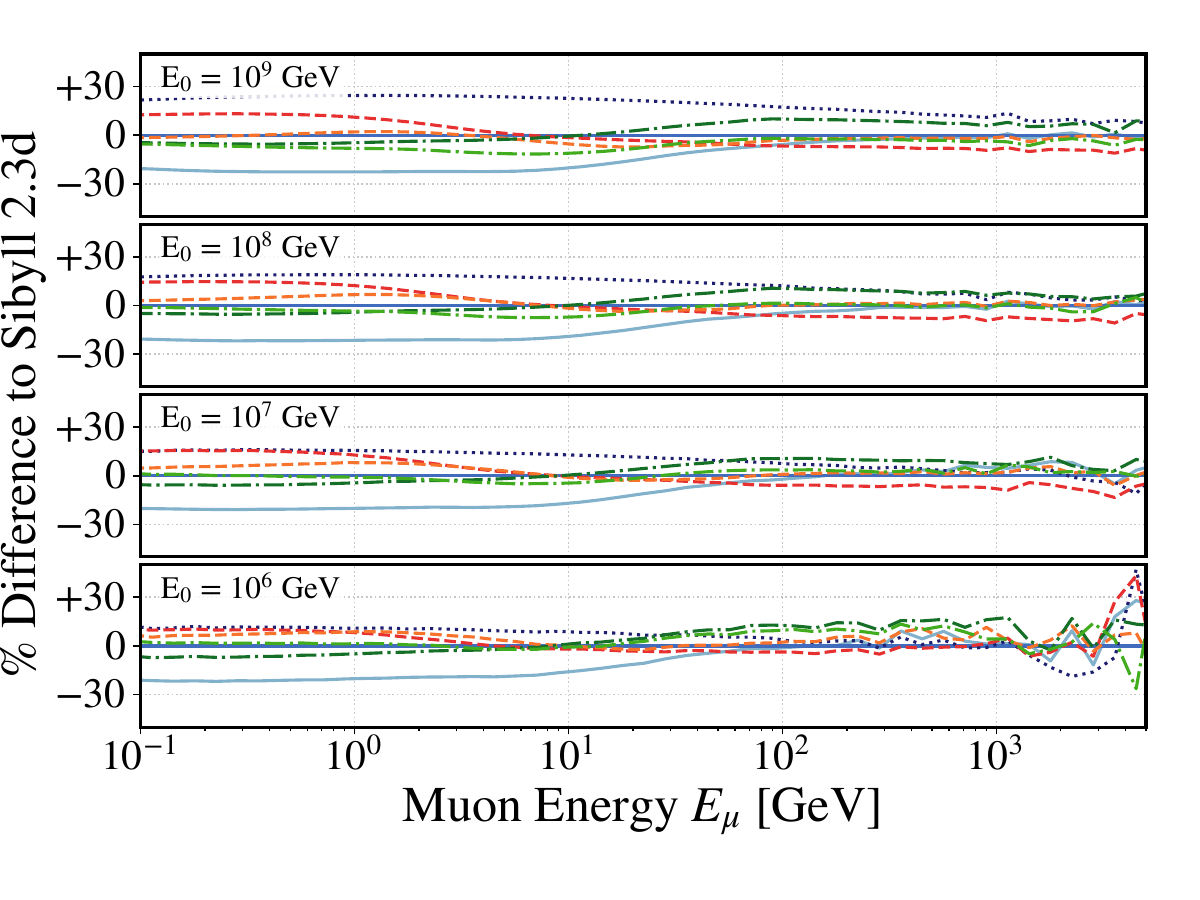}
\caption{Left: Energy spectrum of muons at ground in vertical showers with $E_0 = 10^6$--$10^9$\,GeV for all seven hadronic interaction models, averaged over the primaries with the GSF composition~\cite{fedynitch2026globalsplinefitunified}. Right: Deviation from Sibyll~2.3d, shown separately for each primary energy. At $E_0 = 10^6$\,GeV, the deviations fluctuate strongly above $E_\mu \approx 1$\,TeV, since a shower of this energy contains only a few such muons.}
\label{fig:spectrum}
\end{figure}

In a hybrid detector, the two components are sensitive to muons above very different effective energy thresholds. We therefore use two numbers per shower: $N_\mu^\mathrm{GeV}$, the number of muons at ground with $E_\mu > 1$\,GeV, which IceTop is sensitive to, and $N_\mu^\mathrm{TeV}$, the number of muons with $E_\mu > 500$\,GeV, roughly the energy a muon needs to reach the in-ice detector. A vertical proton shower at $E_0 = 10^6$\,GeV, for instance, contains about $10^4$ muons with $E_\mu > 1$\,GeV but only about 10 with $E_\mu > 500$\,GeV. With Sibyll~2.3d, vertical iron showers yield about 60\% more muons with $E_\mu > 1$\,GeV than proton showers; at $E_\mu = 1$\,TeV, the excess approaches a factor of two, which makes the number of TeV muons more dependent on the assumed composition.

The GSF-averaged spectra in Fig.~\ref{fig:spectrum} have their maximum at $E_\mu \approx 1.5$--2\,GeV and drop rapidly above. The models disagree most at low muon energies: below $E_\mu = 10$\,GeV, Sibyll$^\bigstar$ and Sibyll~2.1 bracket the predictions, up to about 45 percentage points apart. Above $E_\mu \approx 100$\,GeV, the spread shrinks to about 10\% for most models. Relative to Sibyll~2.3d, EPOS-LHC gives more muons at low and fewer at high energies, whereas QGSJet-II-04 behaves the other way around. Sibyll$^\bigstar$ deviates more at higher primary energies, as its modifications increase with the interaction energy~\cite{Riehn:2024prp}.

\begin{figure}[t]
\centering
\includegraphics[width=0.9\textwidth]{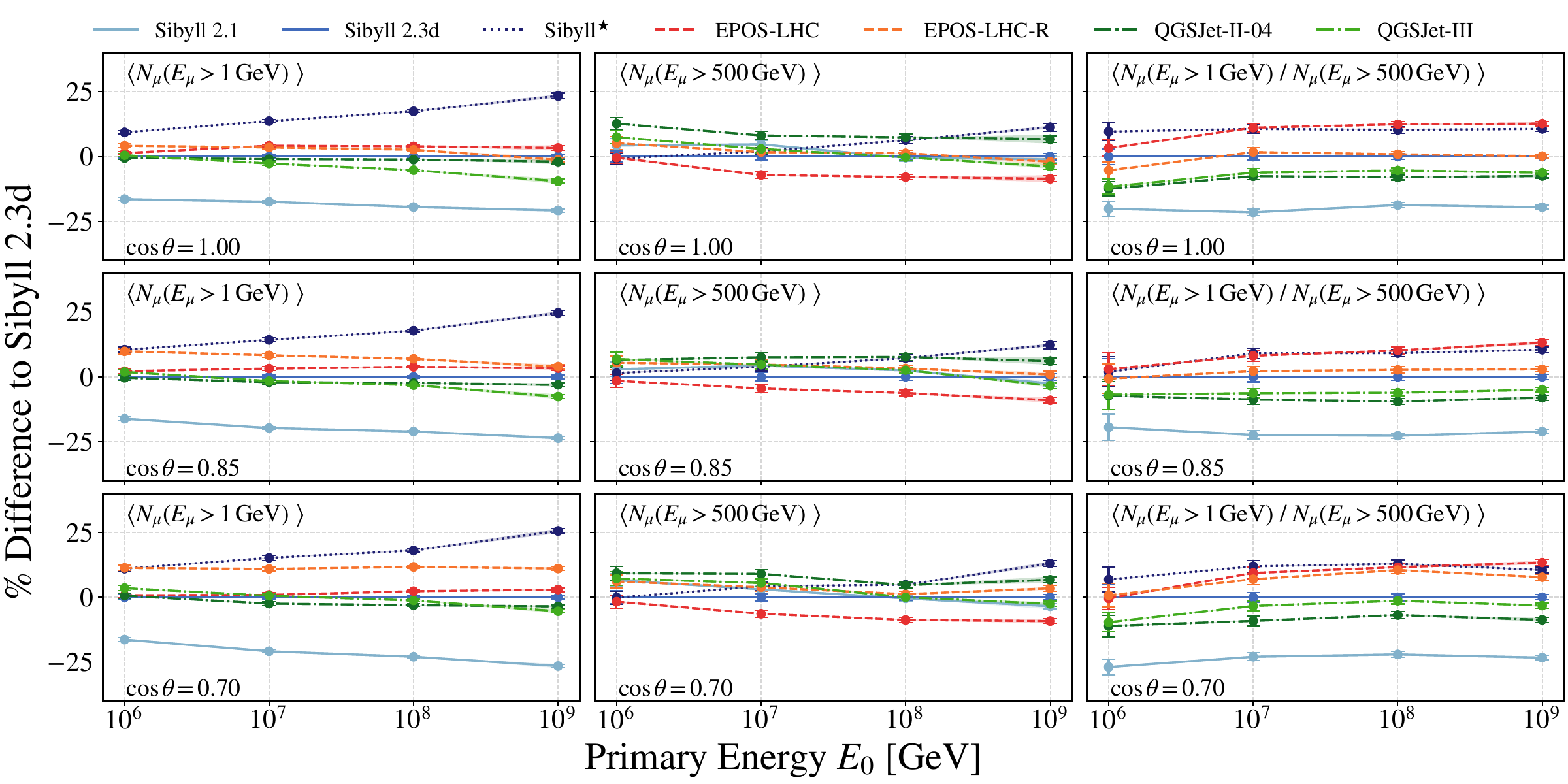}
\caption{Deviation of each model from Sibyll~2.3d, averaged with the GSF composition, for the number of muons with $E_\mu > 1$\,GeV (left), the number of muons with $E_\mu > 500$\,GeV (center) and the ratio of the two, evaluated shower by shower (right). The rows correspond to $\cos\theta = 1.00$, 0.85 and 0.70. Error bars indicate the statistical uncertainties of the simulations; the shaded bands indicate the uncertainty of the GSF composition.}
\label{fig:Nmu}
\end{figure}

Integrated over muon energy (Fig.~\ref{fig:Nmu}), the predictions for $N_\mu^\mathrm{GeV}$ spread by about 30\% at $E_0 = 10^6$\,GeV and about 50\% at $E_0 = 10^9$\,GeV for $\cos\theta = 0.85$ and 0.70. This spread is set by Sibyll$^\bigstar$ at the top and Sibyll~2.1 at the bottom, while the remaining models are mostly within 20\% of each other. For $N_\mu^\mathrm{TeV}$, no model deviates from Sibyll~2.3d by more than about 13\%, with a total spread of up to about 22\%. This behavior follows from the Heitler--Matthews picture~\cite{Matthews:2005sd}. TeV muons are produced in the first few generations of the cascade and are therefore mainly sensitive to differences in the first, highest-energy interactions. GeV muons, in contrast, are produced throughout the cascade, so that even a small deviation in every interaction, e.g.\ in the fraction of energy that stays in the hadronic cascade, accumulates over the generations and shows up mainly in the number of GeV muons. Comparing both muon numbers can therefore indicate whether a model deficiency is already present in the first interactions or builds up over the cascade.

Because both muon numbers grow with the primary energy in nearly the same way, $\langle N_\mu\rangle \propto E_0^{\beta}$ with $\beta \approx 0.91$ for GeV and $\beta \approx 0.82$ for TeV muons, their per-shower ratio is almost independent of the energy scale; it measures how steeply the muon spectrum falls between $E_\mu = 1$ and 500\,GeV. As seen in the right column of Fig.~\ref{fig:Nmu}, the ratio ranks the models differently than $N_\mu^\mathrm{GeV}$. The largest difference in the ratio, between Sibyll~2.1 and EPOS-LHC, reaches up to 48\% for $\cos\theta = 0.70$. Sibyll$^\bigstar$ and EPOS-LHC-R raise both muon numbers, as one would expect if a modification is applied in each interaction. EPOS-LHC and QGSJet-II-04, on the other hand, move the two numbers in opposite directions: compared with QGSJet-II-04, EPOS-LHC produces about 6\% more GeV and 12\% fewer TeV muons for $\cos\theta = 0.85$ above $E_0 = 10^6$\,GeV, which changes the ratio by about 20\%. This is consistent with the IceCube measurements~\cite{IceCubeCollaboration:2022tla,IceCube:2025baz}, in which EPOS-LHC predicts too many GeV muons relative to the measured number of TeV muons and therefore cannot describe both muon numbers at the same time. The two muon numbers thus probe complementary properties of the models, namely the total muon yield and the spectral shape.

%=====================================================================
\section{Apparent Maximum Muon Production Depth}
\label{sec:Xmumax}
%=====================================================================
\begin{figure}[t]
\centering
\includegraphics[width=0.9\textwidth]{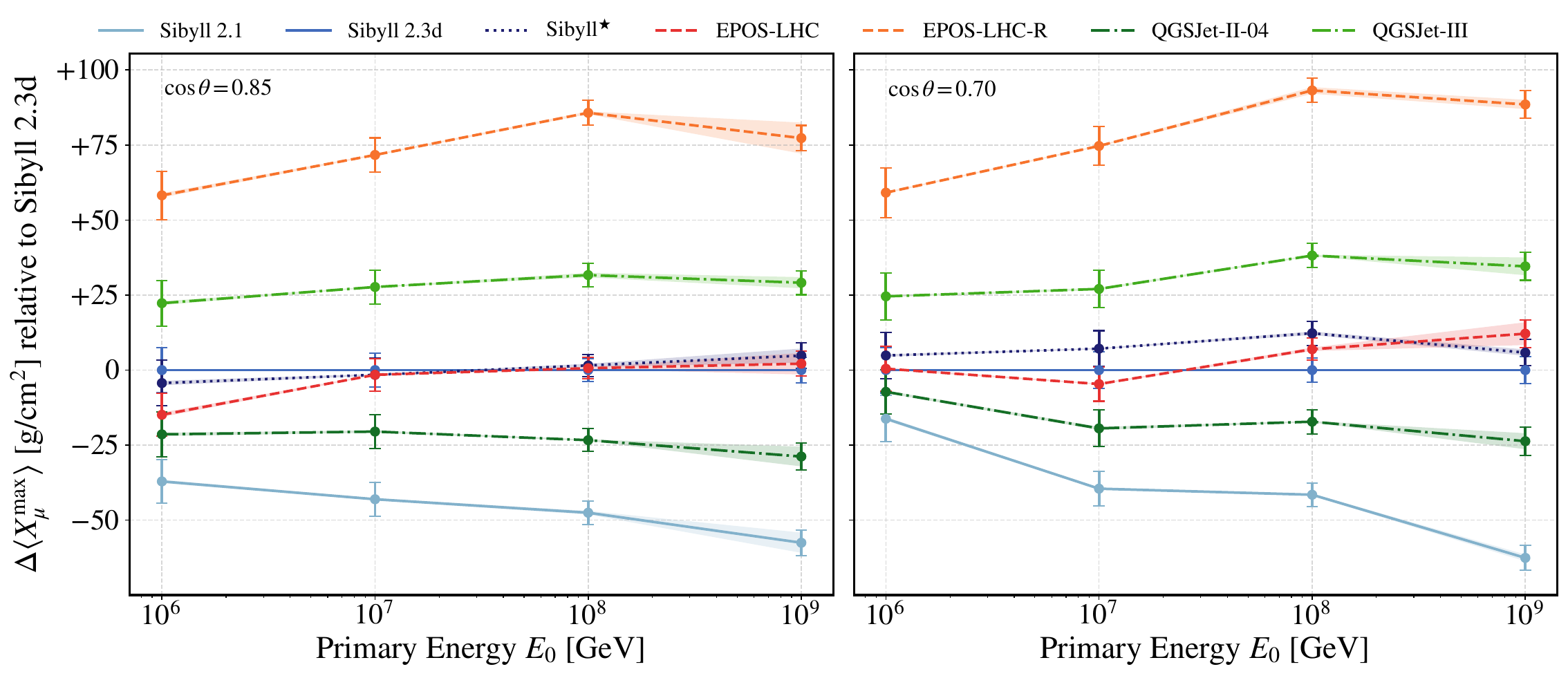}
\caption{Shift of the GSF-averaged apparent maximum muon production depth $\langle X_\mu^\mathrm{max}\rangle$ of each model with respect to Sibyll~2.3d, using only showers whose maximum lies above the observation level, for $\cos\theta = 0.85$ (left) and 0.70 (right). Error bars and bands as in Fig.~\ref{fig:Nmu}.}
\label{fig:Xmumax}
\end{figure}

Each muon is assigned the slant depth at which its parent meson decayed. The distribution of these depths follows the longitudinal evolution of the hadronic cascade. Since only muons arriving at the detector can be observed, we restrict the distribution to muons that reach the ground with $E_\mu > 1$\,GeV and call its maximum the apparent maximum muon production depth, $X_\mu^\mathrm{max}$. A measurement requires this maximum to be located above the detector. For $\cos\theta = 0.70$ this is the case for at least 89\% of the proton showers, but for $\cos\theta = 0.85$ at $E_0 = 10^9$\,GeV the fraction can fall to 22\%, so that the remaining sample is enriched in heavy nuclei. Inclined showers, $\cos\theta \lesssim 0.85$ up to $E_0 = 10^8$\,GeV and $\cos\theta \approx 0.70$ at $E_0 = 10^9$\,GeV, are therefore preferable.

At the Pierre Auger Observatory, the production depth was measured with detectors far from the shower axis~\cite{PierreAuger:2014zay}. A newer method based on gradient-boosted decision trees reconstructs $X_\mu^\mathrm{max}$ with a resolution of about 30\,g/cm$^2$ in simulations without detector effects~\cite{Kravka:2023tyf}. We expect similar performance when applied to IceTop data.

With Sibyll~2.3d and $\cos\theta = 0.85$, the muon production of iron showers peaks 85--190\,g/cm$^2$ higher in the atmosphere than that of proton showers. Figure~\ref{fig:Xmumax} shows that the model predictions for $\langle X_\mu^\mathrm{max}\rangle$ deviate from Sibyll~2.3d by as much as about 90\,g/cm$^2$. The deepest maximum is found for EPOS-LHC-R and the second deepest for QGSJet-III. Sibyll~2.1 and QGSJet-II-04 predict a shallower $X_\mu^\mathrm{max}$ than Sibyll~2.3d, and the difference between Sibyll~2.1 and EPOS-LHC-R reaches about 135\,g/cm$^2$ for $\cos\theta = 0.85$ and 150\,g/cm$^2$ for $\cos\theta = 0.70$. Although Sibyll$^\bigstar$ predicts the most muons, its maximum stays within about 15\,g/cm$^2$ of Sibyll~2.3d, because it alters which secondaries are produced, but leaves cross sections and inelasticity unchanged~\cite{Riehn:2024prp}. While the muon numbers depend mostly on how much energy stays in the hadronic channel~\cite{Albrecht:2021cxw}, $X_\mu^\mathrm{max}$ indicates at which depth the cascade evolves. For EPOS-LHC-R, a smaller proton--air cross section and larger elasticity~\cite{Pierog:2025ixr} are in agreement with its deep maximum.

%=====================================================================
\section{Slope of the Lateral Distribution}
\label{sec:lat}
%=====================================================================
To characterize the lateral distribution of muons with $E_\mu > 1$\,GeV, we fit the density between 35 and 1000\,m from the axis with the modified Greisen function~\cite{Greisen:1960wc},
\begin{equation}
\rho_\mu(r) = \rho_0 \, r^{-3/4} \left(1 + \frac{r}{r_M}\right)^{-\gamma_\mu}, \qquad r_M = 320\,\mathrm{m},
\label{eq:greisen}
\end{equation}
where $\rho_0$ is the normalization and $\gamma_\mu$ describes the slope. A similar function is used in the per-shower muon reconstruction in IceTop~\cite{IceCube:2023suf,Lincoln:ICRC2025}. For $\cos\theta = 0.85$, the fitted $\gamma_\mu$ lies between about 2.4 and 3.6 and rises with energy. At $\cos\theta = 0.70$ it is lower by about 0.5, because the muons originate at a larger distance from the detector. EPOS-LHC-R and QGSJet-III yield steeper profiles than the other models, i.e.\ their muons are more concentrated near the axis, consistent with their deeper muon production (Sec.~\ref{sec:Xmumax}). At 800\,m, $E_0 = 10^9$\,GeV and $\cos\theta = 0.85$, EPOS-LHC-R consequently predicts a density about 10\% below Sibyll~2.3d, although its total muon number is about 4\% higher. The slope parameter itself varies little between the models, by about 2\% on average and 7\% at most. Using it to discriminate the models would therefore require a precision of about 1\%, including detector effects.

Since the transverse momentum of the parent mesons is nearly universal~\cite{Cazon:2022msf}, the lateral spread is set mainly by the production height and the muon energy. Muons produced higher in the atmosphere travel a longer path and spread further from the axis. Muons of lower energy are emitted at larger angles, so a softer energy spectrum also widens the distribution. Sibyll~2.1 and QGSJet-II-04 produce their muons higher up but have a harder spectrum (lower GeV-to-TeV ratio). The two effects counteract each other, which may explain why their slope stays close to that of Sibyll~2.3d. For EPOS-LHC-R, the deeper production appears to dominate, whereas for QGSJet-III the deeper production and the harder spectrum both lead to a steeper distribution.

%=====================================================================
\section{Combining the Observables}
\label{sec:combined}
%=====================================================================
\begin{figure}[t]
\centering
\includegraphics[width=0.9\textwidth]{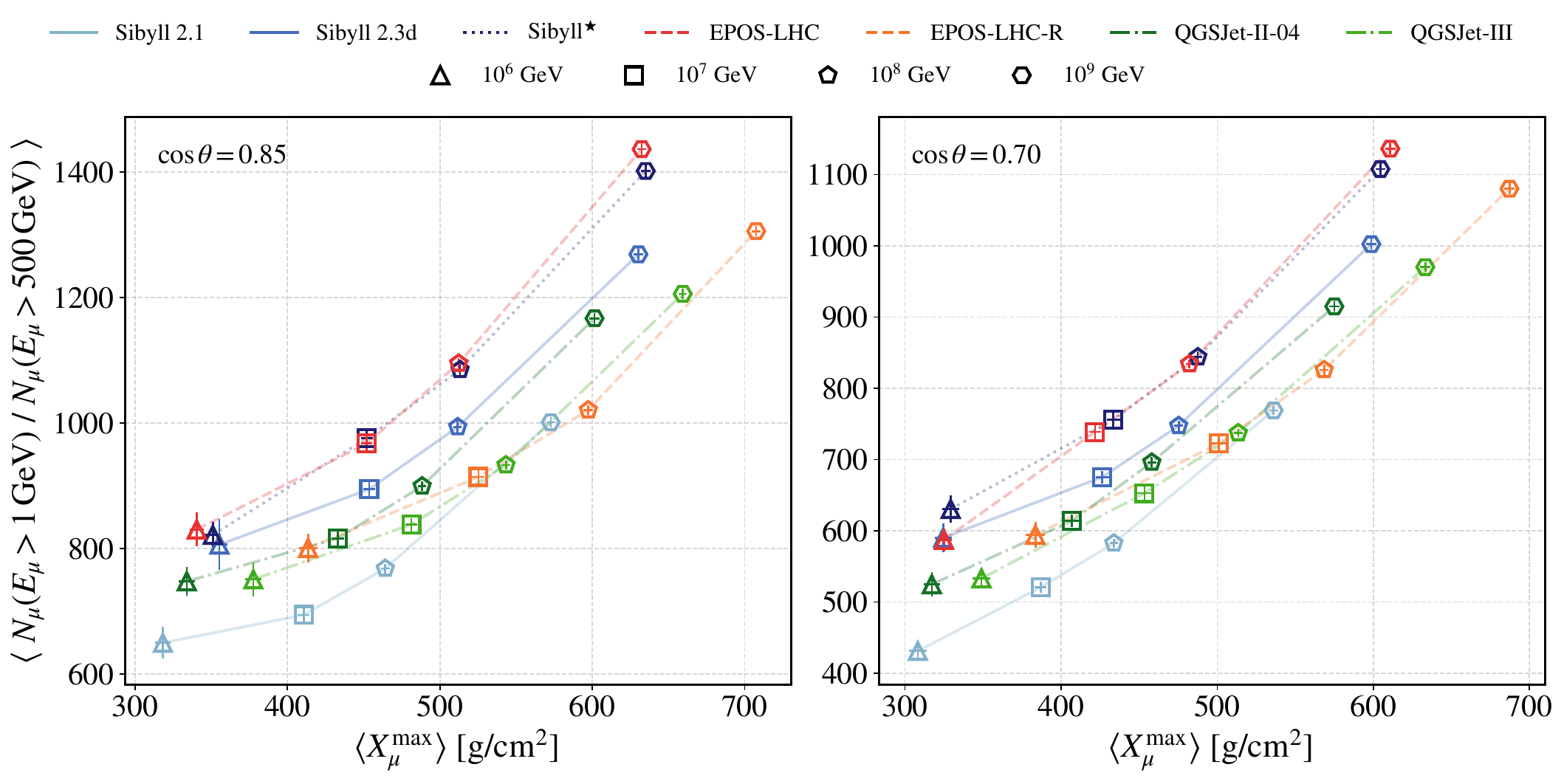}
\caption{GSF-averaged ratio of GeV to TeV muons as a function of $\langle X_\mu^\mathrm{max}\rangle$, using showers whose maximum lies above ground. Colors denote the models, markers the primary energies; the uncertainties combine simulation statistics and the composition uncertainty. Left: $\cos\theta = 0.85$; right: $\cos\theta = 0.70$.}
\label{fig:2d}
\end{figure}

In Fig.~\ref{fig:2d}, the GeV-to-TeV ratio is plotted against $\langle X_\mu^\mathrm{max}\rangle$. Most of the separation between the models is along the depth axis, but the ratio pulls EPOS-LHC and Sibyll$^\bigstar$ apart from the others, so that the three Sibyll versions and the two EPOS versions each lie in distinct parts of the plane.

Combining the observables also helps to distinguish model differences from a change in the primary composition. In the superposition picture~\cite{Albrecht:2021cxw}, a nucleus of mass $A$ behaves like $A$ proton showers of energy $E_0/A$, which produce more muons and develop higher in the atmosphere. A heavier composition therefore always increases the muon number and decreases $X_\mu^\mathrm{max}$, i.e.\ it moves the two observables in opposite directions. This holds for any mixture of primaries, since both observables depend mainly on $\langle \ln A\rangle$. All seven models reproduce this behavior: from proton to iron, they predict 26--63\% more GeV muons and a maximum that is 40--210\,g/cm$^2$ shallower. A model difference that does not follow this pattern cannot be caused by the composition. Three models show such differences clearly. Sibyll$^\bigstar$ predicts up to 25\% more GeV muons than Sibyll~2.3d at an almost unchanged $\langle X_\mu^\mathrm{max}\rangle$, whereas a composition heavy enough to produce these muons would make the maximum at least 30\,g/cm$^2$ shallower. EPOS-LHC-R predicts more muons and a deeper maximum, Sibyll~2.1 fewer muons and a shallower maximum, so both move the two observables in the same direction. QGSJet-II-04 shows the same pattern as Sibyll~2.1 on a smaller scale. QGSJet-III predicts a deeper maximum and, at high energies, fewer muons, as a lighter composition would, but below $E_0 = 10^9$\,GeV its maximum is shifted more than such a composition would cause. For these two models, however, the deviations from the composition pattern are small compared to realistic uncertainties. The small differences between Sibyll~2.3d and EPOS-LHC, in contrast, could also result from a moderate change in composition.

%=====================================================================
\section{Summary}
\label{sec:summary}
%=====================================================================
We investigated how seven hadronic interaction models, including the most recent ones, differ in hybrid muon observables accessible to a detector like IceCube. The predictions vary by up to about 50\% for the number of GeV muons, 22\% for the number of TeV muons, 48\% for their ratio and 150\,g/cm$^2$ for $X_\mu^\mathrm{max}$; the lateral slope changes by only a few percent. Each observable tests different models: the number of GeV muons singles out Sibyll~2.1 and Sibyll$^\bigstar$, the GeV-to-TeV ratio reveals the different spectral shapes of EPOS-LHC and the QGSJet models, and $X_\mu^\mathrm{max}$ the deep cascade of EPOS-LHC-R. Using multiple observables therefore provides complementary constraints on the models. Taken together, muon numbers and $X_\mu^\mathrm{max}$ can most clearly distinguish the differences of Sibyll$^\bigstar$, EPOS-LHC-R and Sibyll~2.1 from a change in composition. The separation power under realistic uncertainties will be quantified in Ref.~\cite{Pyras:paper}. Coincident IceTop and IceCube data, with per-shower reconstructions under development~\cite{IceCube:2023suf,Lincoln:ICRC2025,Draper_2026}, and in the future IceCube-Gen2~\cite{IceCube-Gen2:2020qha} can help to locate the origin of the muon deficit: whether it is already present in the first interactions or builds up over the cascade, and whether it arises from the number of muons produced or from the depth at which the cascade develops.
\acknowledgments
We thank Tanguy Pierog, Lincoln Draper and Ralph Engel for helpful discussions. The authors acknowledge the support and resources from the Center for High Performance Computing at the University of Utah. F.\,R.\ acknowledges funding from the German Research Foundation (DFG) via the Collaborative Research Center SFB1491 ``Cosmic Interacting Matters -- From Source to Signal''.

{\fontsize{8}{8.5}\selectfont
\setlength{\bibsep}{0pt plus 0.3ex}
\bibliographystyle{unsrt-abbrv}
\bibliography{refs}
}

\end{document}